\documentclass[sigconf]{acmart}
\definecolor{paperblue}{HTML}{0866FF}
\definecolor{paperorange}{HTML}{E0700F}
\copyrightyear{2027}
\acmYear{2027}
\setcopyright{cc}
\setcctype{by}
\acmConference[WSDM '27]{Proceedings of the Twentieth ACM International Conference on Web Search and Data Mining}{February 15--19, 2027}{Hong Kong, China}
\acmBooktitle{Proceedings of the Twentieth ACM International Conference on Web Search and Data Mining (WSDM '27), February 15--19, 2027, Hong Kong, China}
\acmDOI{10.1145/3862322.3877454}
\acmISBN{979-8-4007-3117-4/2027/02}
\newcommand{\NDaysText}{twelve}
\newcommand{\DropMaxDev}{0.014}
\newcommand{\RelOneMin}{+26\%}
\newcommand{\RelLightOneMin}{+29\%}
\newcommand{\RelOneFive}{+14\%}
\newcommand{\RelFiveSixty}{+6.6\%}
\newcommand{\RelOneTwoH}{+1.0\%}
\newcommand{\RelTwoH}{\ensuremath{-}2.8\%}
\newcommand{\ObsRatio}{2.5}
\newcommand{\RecapLtOneM}{60\%}

\newcommand{\RecapOneFiveM}{22\%}
\newcommand{\RecapFiveSixtyM}{6\%}
\newcommand{\RecapAll}{6\%}
\newcommand{\TotPrevLtOneM}{\ensuremath{-}2\%}
\newcommand{\InterLtTen}{66\%}

\newcommand{\InterOneMin}{52\%}
\newcommand{\MechSameType}{+21\%}
\newcommand{\MechDiffType}{+8\%}
\newcommand{\MechSameObj}{+13\%}
\newcommand{\MechDiffObj}{+22\%}
\newcommand{\FadeText}{one to two hours}
\newcommand{\PcRelSaveTen}{44\%}

\newcommand{\PcRelSaveThirty}{16\%}

\newcommand{\SimUserDays}{7.2 million}

\newcommand{\SimBurstFirst}{56\%}

\newcommand{\SimTau}{4}

\newcommand{\BTwoNDaysText}{five}
\newcommand{\BTwoRelOneMin}{+26\%}
\newcommand{\BTwoRelOneFive}{+13\%}
\newcommand{\BTwoRelFiveSixty}{+5.8\%}
\newcommand{\BTwoRecapLtOneM}{63\%}
\newcommand{\BTwoPcRelSaveTen}{42\%}

\newcommand{\AddLtOneM}{40\%}            %
\newcommand{\TotPrevGeOneHAbs}{14\%}     %
\newcommand{\SendRelOneMin}{10\%}        %
\newcommand{\CtrRelOneMin}{15\%}         %
\newcommand{\DayBetaLightRel}{1.5\%}     %

\begin{document}

\title{Pushes in a Burst Share Their Clicks: Randomized Evidence from a Notification Filter}

\author{Yufan Liu}
\authornote{Both authors contributed equally to this research.}
\affiliation{%
  \institution{Meta}
  \city{Menlo Park}
  \state{CA}
  \country{USA}}
\email{yufanl@meta.com}

\author{Bharath Narasimhan}
\authornotemark[1]
\affiliation{%
  \institution{Meta}
  \city{Menlo Park}
  \state{CA}
  \country{USA}}
\email{nbs@meta.com}

\renewcommand{\shortauthors}{Yufan Liu and Bharath Narasimhan}

\begin{abstract}
Push notification filters decide which pushes to send by predicting the clicks each will receive.
On a social network, pushes arrive in bursts, and pushes in a burst are substitutes: a click on one is often a click another would have received.
We measure this substitution with a randomized holdout in a push filter: for a random set of users, every push the filter scores is withheld with a small fixed probability.
When another push is triggered within a minute of a withheld push, \RecapLtOneM{} of the clicks the withheld push would have received go instead to the pushes that follow it within the hour, so such a push, when sent, adds only \AddLtOneM{} of the clicks credited to it.
Across all candidates, including those with no later candidate within the hour, only \RecapAll{} of lost clicks are recovered.
We also find that a sent push lowers clicks on the next push for only \FadeText, while a naive comparison in logs puts the effect at many hours.
Both findings point to a simple signal for deciding which pushes to cut: how recently the previous push arrived and whether it has the same notification type, such as comment or mention.
In an offline evaluation of removing 10\% of delivered pushes, a rule that adds this signal to a coarse version of the filter's score loses \PcRelSaveTen{} fewer clicks than the coarse score alone.
\end{abstract}



\maketitle

\section{Introduction}\label{sec:intro}
Push notifications bring people back to an app, but too many can lead users to ignore them or turn them off~\cite{pielot2014insitu,mehrotra2016myphone}.
On a social network, events such as comments, mentions or live videos trigger \emph{candidate} notifications, and each candidate has the \emph{notification type} of its event.
Filters cap how many pushes a person gets~\cite{zhao2018pinterest,gupta2016email,gao2018nearrealtime} and choose among candidates by predicted engagement~\cite{gauci2018horizon}, by the activity a send adds~\cite{zhang2022instagram}, or by a policy learned from logs~\cite{obrien2022should,yuan2022offline}.
Every cut loses the clicks the push would have added, so a filter should cut the pushes that add the fewest.

A viral comment thread, a burst of mentions or a live video produces several candidates within seconds or minutes.
We call two consecutive candidates for the same user a \emph{burst} if they arrive less than five minutes apart.
Pushes in such a burst are substitutes, in the sense that a click on one is often a click another would have received.
A filter that credits each push with its own predicted clicks therefore overrates pushes in bursts and, when it has to cut, keeps pushes that add little.
Uplift models trained on randomly withheld notifications~\cite{zhang2022instagram} estimate what one push adds given the others, which gives the downside of removing a single push but not of removing several pushes from the same burst.
How strongly pushes substitute for each other, and over what gap, has not been measured with randomization.

\begin{figure}[t]
\centering
\input{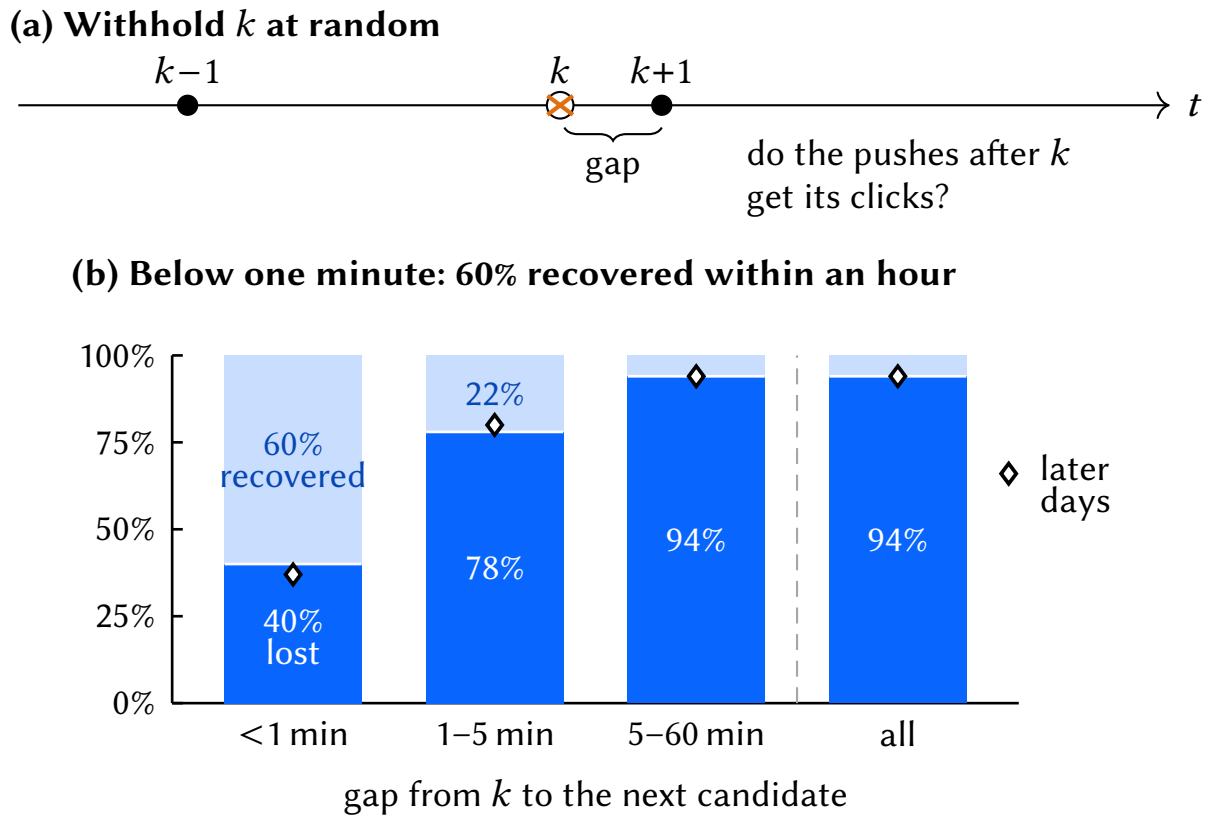}
\vspace{-2mm}
\caption{Substitution between pushes. (a) Random withholding. (b) Clicks recovered within an hour (light) and still lost (dark), by gap to the next candidate. The last bar pools all candidates, including those with no later candidate within the hour. Diamonds: replication on five later days.}
\Description{The timeline shows three consecutive candidates with the middle push withheld. Later pushes recover 60 percent of lost clicks when the next candidate follows within a minute, 22 percent at one to five minutes and 6 percent at five to sixty minutes. Across all candidates, recovery is 6 percent.}
\label{fig:hook}
\end{figure}

In logs, a push that closely follows another gets fewer clicks, but logs cannot say why: the earlier push may have taken the click, or pushes in bursts may be less clickable to begin with, because bursts come from different users, content and moments than isolated pushes.
To separate the two, we use a randomized holdout built into a push filter on a large social network: for a random set of users, each candidate the filter scores is withheld with a small fixed probability (Section~\ref{sec:design}).
Withholding candidate $k$ shows how many of the clicks $k$ would have received go instead to the pushes that follow it (Figure~\ref{fig:hook}b).
It also lengthens the gap before candidate $k{+}1$, so comparing $k{+}1$'s clicks when $k$ was withheld and when it was kept (Figure~\ref{fig:hook}a) gives the effect of a sent push on the next one as a function of the gap, which we call the \emph{gap penalty}.

When another candidate follows within a minute of a withheld push, \RecapLtOneM{} of the clicks the withheld push would have received go instead to the pushes that follow it within the hour (Figure~\ref{fig:hook}b), so such a push, when sent, adds only \AddLtOneM{} of the clicks credited to it.
This share falls to \RecapOneFiveM{} at 1--5 minutes and \RecapFiveSixtyM{} at 5--60 minutes.
Removing two pushes less than 10 seconds apart loses \InterLtTen{} more clicks than the two single removals combined, because when either push is removed alone, the other recovers part of its clicks; adding up per-push effects therefore understates the impact of cutting a burst.
The gap penalty is gone within \FadeText, whereas logs, read causally, put it at many hours.
These findings point to a simple signal for choosing which pushes to cut: how recently the previous candidate arrived and whether it is the same notification type.
In an offline evaluation of removing 10\% of delivered pushes, adding this signal to a coarse version of the filter's score loses \PcRelSaveTen{} fewer clicks than the coarse score alone (Section~\ref{sec:policy}).

These results carry three lessons for notification filters.
Per-push credit is nearly right outside bursts but overstates pushes inside them.
A push's effect on clicks is local in time, so filters should thin bursts and need not space pushes far apart.
And measuring spacing effects requires a randomized holdout.

Our contributions are:
\begin{itemize}
\item \textbf{Measurement.} Randomized estimates of how strongly pushes substitute for each other and how fast this fades with the gap, from \NDaysText{} days of filter data and replicated on \BTwoNDaysText{} later days (Section~\ref{sec:results}).
\item \textbf{Bias in log-based estimates.} In logs, the gap penalty appears to last many hours; in the randomized data, it is gone within \FadeText. A simulation shows that bursts alone can produce this difference (Sections~\ref{sec:design} and~\ref{sec:results}).
\item \textbf{Choosing which pushes to cut.} A rule that cuts pushes based on how recently the previous candidate arrived and whether it has the same type. We evaluate it offline and correct for pairs of pushes removed together (Section~\ref{sec:policy}).
\end{itemize}

\section{Design and formulation}\label{sec:design}
\noindent\textbf{Randomization.}
For a random cohort of users, each candidate is logged with its score and decision time, and after scoring its push is withheld independently with a small fixed probability $p$, so withheld candidates have scores too~\cite{li2011unbiased,klasnja2015mrt}.
We use \NDaysText{} days (billions of scored candidates) and order each user-day's candidates by decision time.
We assume \emph{random withholding} (A1), meaning the draws are independent of the candidate stream and of all potential outcomes, and \emph{fixed arrivals} (A2), meaning withholding does not change which candidates arrive.
A2 can fail if a delivered push brings the user back and their activity triggers new candidates; Section~\ref{sec:results} shows the resulting imbalances are small.

\noindent\textbf{Impact of removing a set of pushes.}
Fix a user-day with candidates $1,\dots,n$ and the policy, which may react to earlier sends.
Let $D\in\{0,1\}^n$ mark the withheld candidates and $F(d)$ be the expected clicks given $D=d$ and the candidate stream.
Withholding a set $R$ of candidates, chosen from pre-treatment information, on top of the randomization changes expected clicks by
\begin{equation}\label{eq:expansion}
\textstyle\Delta(R)=(1-p)\sum_{k\in R}\delta_k+(1-p)^2\sum_{\{k,l\}\subseteq R}I_{kl}+r_3(R),
\end{equation}
where $\delta_k$ is the effect of removing $k$ alone, $I_{kl}$ is the pairwise interaction, both averaged over the other draws, and $r_3$ collects interactions among three or more candidates.
This is the M\"obius expansion of $F$~\cite{odonnell2014}; a term of order $m$ enters only if none of its candidates is already withheld, which has probability $(1-p)^m$.
Under A1--A2, $\delta_k$ is the difference in mean clicks between withheld and kept $k$, and $I_{kl}$ is the $2{\times}2$ contrast on pairs withheld together, which occur at rate $p^2$, as in low-order interference models~\cite{cortez2023lowerorder,dasgupta2015factorial}.
If interactions vanish beyond a window $w$, the first-order sum is exact when no two removed candidates lie within $w$ of each other, and the second-order sum when no three lie within $w$ of one another.

\noindent\textbf{Recovered share.}
Let $D_k$ indicate assignment to withholding and $Y_k$ a push click within 24 hours of candidate $k$'s decision.
Let $L_k$ count such clicks on later candidates arriving within the hour on the same user-day.
For gap bin $g$ to the next candidate, we divide the increase in later clicks by the clicks lost on $k$,
\begin{equation}\label{eq:recovery}
R(g)=\frac{\mathbb E[L_k\mid D_k=1,g]-\mathbb E[L_k\mid D_k=0,g]}
{\mathbb E[Y_k\mid D_k=0,g]-\mathbb E[Y_k\mid D_k=1,g]}.
\end{equation}
We exclude the heaviest user-days.

\begin{figure*}[t]
\centering
\input{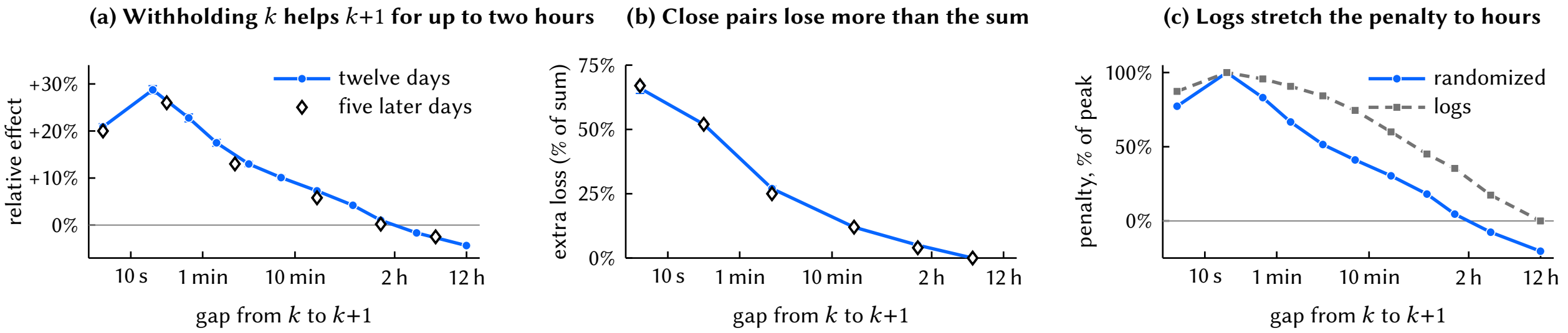}
\vspace{-2mm}
\caption{How substitution fades with the gap. (a) Gap penalty: relative increase in the chance that $k{+}1$ is delivered and clicked when $k$ is withheld; 95\% confidence intervals are mostly smaller than the markers. (b) Extra loss from withholding both $k$ and $k{+}1$, as a share of the two single withholdings combined, counting only clicks on the two pushes. (c) Penalty on $k{+}1$ as a share of its level at 10--30\,s, where both curves peak: randomized, from (a); logs, one minus the click rate relative to gaps of 6\,h or more, from eleven of the twelve days. Diamonds: replication on five later days, in coarser bins.}
\Description{Three plots show how substitution varies with time between candidates. The effect on the next push peaks at ten to thirty seconds. The extra loss from removing both pushes falls from 66 percent below ten seconds to nearly zero after two hours. At one to two hours the randomized penalty retains 5 percent of its peak, compared with 35 percent in the logs.}
\label{fig:main}
\end{figure*}

\noindent\textbf{Gap penalty.}
For consecutive candidates $k$ and $k{+}1$, let $s=t_{k+1}-t_k$ be the gap between their decision times.
The gap penalty is the effect of withholding $k$ while the filter otherwise runs as usual, known in micro-randomized trials as an excursion effect~\cite{boruvka2018excursion,qian2021binary}:
\[\tau(s)=\mathbb{E}[Y_{k+1}\mid D_k{=}1,D_{k+1}{=}0,s]-\mathbb{E}[Y_{k+1}\mid D_k{=}0,D_{k+1}{=}0,s],\]
reported relative to the second term.
Withholding $k$ does not change when $k{+}1$ arrives (A2), so $s$ is fixed before treatment.

\noindent\textbf{Why logs fail.}
Logs cannot tell whether an earlier push took the click or pushes in bursts are less clickable to begin with.
A world with no gap penalty, in which bursts bring shorter gaps and content that is less clickable by just the right amount, can produce exactly the same gaps, daily counts and clicks as a world with one.
Withholding at random separates the two, because it lengthens the gap without changing the burst.

\noindent\textbf{Simulation.}
To check the estimators against a known truth, we simulate \SimUserDays{} user-days.
Heavier recipients get more and larger bursts of lower-impact content, the policy reacts to recent sends, pushes are withheld at random as they are online, and the true gap penalty fades over about \SimTau{} minutes.
The randomized estimate recovers the \SimTau-minute fade, while the log-based curve keeps rising for hours, as it does online.
When whole bursts are deleted, adding up single-removal effects understates the loss by \SimBurstFirst{}, while adding the pairwise term in~\eqref{eq:expansion} brings the error within noise; when bursts are thinned, single-removal effects suffice.

\noindent\textbf{Inference and checks.}
We registered gap bins, volume bands and gap hypotheses.
Standard errors come from a jackknife that leaves out one of 100 random groups of user-days at a time~\cite{kott2001jackknife}.
We report only relative quantities and omit $p$, volumes and absolute click rates.
The withholding rate stays within \DropMaxDev{} percentage points of $p$ across hours, score deciles, notification types and volume bands, and successive withholding decisions are independent.
In a placebo test, withholding $k{+}1$ does not change $k$'s clicks before $k{+}1$.

\section{Results}\label{sec:results}
\noindent\textbf{Recovery.}
When $k$ is withheld and the next candidate follows within a minute, the pushes that follow $k$ within the hour get \RecapLtOneM{} of the clicks lost on $k$.
This share falls to \RecapOneFiveM{} at 1--5\,min and \RecapFiveSixtyM{} at 5--60\,min (Figure~\ref{fig:hook}b).
Pooled recovery is only 6\% because 54\% of withheld candidates, which would otherwise get 68\% of clicks, have no later candidate within the hour.

\noindent\textbf{Gap penalty.}
Withholding $k$ raises the probability that $k{+}1$ is delivered and clicked by \RelOneMin{} when $k{+}1$ follows 10\,s to 1\,min later, by \RelOneFive{} at 1--5\,min and by \RelFiveSixty{} at 5--60\,min (Figure~\ref{fig:main}a).
The effect is near zero at 1--2\,h (\RelOneTwoH) and slightly negative beyond 2\,h (\RelTwoH).
As registered, it is positive below five minutes and declines steadily with the logarithm of the gap from 10\,s to 2\,h; the registered prediction that it vanishes beyond 2\,h fails on the small negative effect, which may reflect selection.
At 10\,s--1\,min, withholding $k$ makes the filter send $k{+}1$ \SendRelOneMin{} more often, and a sent $k{+}1$ is clicked \CtrRelOneMin{} more often.
For the extra sends alone to explain the higher click rate, they would have to be clicked more than two and a half times as often as the others.
The effect shrinks with daily volume. At 10\,s--1\,min it is \RelLightOneMin{} in the lowest band of daily candidate counts and indistinguishable from zero in the heaviest. The lowest band holds nearly all user-days.

\noindent\textbf{Logs overstate how long the penalty lasts.}
In logs, the push after a sent push is clicked \ObsRatio{} times as often after a gap of 6\,h or more as after 10--30\,s. Read causally, this puts the penalty at many hours.
At 1--2\,h, logs still show 35\% of the penalty at 10--30\,s, while the randomized estimate shows 5\% (Figure~\ref{fig:main}c).

\noindent\textbf{Which pushes substitute.}
Withholding a candidate that follows an hour of quiet, typically the first push of a burst, raises clicks on the pushes that follow it within the hour by \TotPrevGeOneHAbs; withholding one that follows another candidate within a minute changes them by \TotPrevLtOneM.
The first push of a burst takes clicks the later pushes would otherwise get, while removing a later push frees almost nothing for the pushes after it.
Because these totals count clicks on every push that follows, they hold even if withholding changes which candidates arrive.
At 10\,s--5\,min, withholding $k$ raises $k{+}1$'s clicks by \MechSameType{} when the two share a notification type and by \MechDiffType{} when they do not, and by \MechDiffObj{} when $k{+}1$ is about a different post or comment against \MechSameObj{} when it is about the same one.
Substitution is strongest between pushes of the same type, and it is not mainly a repeat of the same content.

\noindent\textbf{Removing pairs.}
Counting only clicks on the two pushes themselves, removing both pushes of a consecutive pair loses \InterLtTen{} more clicks than the two single removals combined when they are less than 10\,s apart, and \InterOneMin{} more at 10\,s--1\,min; the extra loss is near zero beyond 2\,h (Figure~\ref{fig:main}b).
Adding up single-removal effects therefore understates the loss from cutting a burst, and when single removals lose the same number of clicks, thinning a burst loses fewer clicks than deleting it whole.

\noindent\textbf{Earlier pushes.}
Pushes earlier in the day matter much less.
When the previous 1--12\,h hold few candidates, each additional push withheld in that window raises the chance that a later push is delivered and clicked by only \DayBetaLightRel, against \RelFiveSixty{} to \RelOneMin{} for withholding the previous candidate within an hour.

\noindent\textbf{Robustness and replication.}
Sample selection creates two small imbalances between arms: the share of candidates whose previous candidate arrived within five minutes differs by about 0.3 percentage points, and the chance of a later candidate that day by 0.4 points (about 0.1 within five minutes), so withholding slightly changes which candidates arrive.
Neither imbalance changes any gap bin's share by more than 2.2\% in relative terms.
To produce the short-gap effects, the extra pairs would need 13 times their bin's click rate at 10\,s--1\,min and 4 times at 5--60\,min.
On \BTwoNDaysText{} later days analyzed after the estimates were fixed, the gap penalty is \BTwoRelOneMin, \BTwoRelOneFive{} and \BTwoRelFiveSixty{} in the three short-gap bins, and recovery below one minute is \BTwoRecapLtOneM{} (diamonds in Figures~\ref{fig:hook}b and~\ref{fig:main}).

\section{Choosing which pushes to cut}\label{sec:policy}
\begin{figure}[t]
\centering
\input{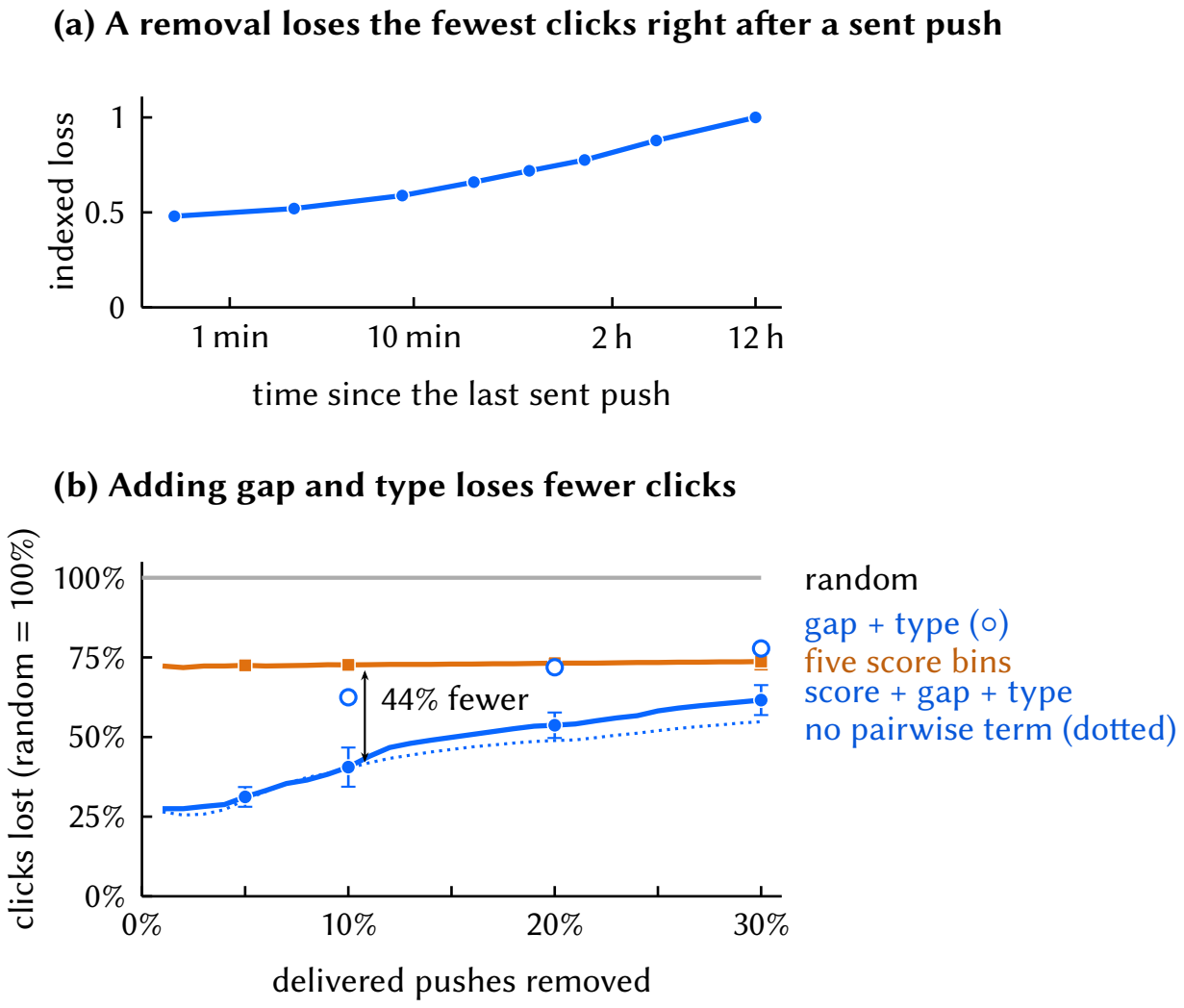}
\vspace{-2mm}
\caption{Offline removal rules. (a) Click loss from removing a push, by time since the last sent push, relative to the longest gap. (b) Clicks lost relative to random removal, by share of delivered pushes removed. Solid: with the pairwise term; dotted: without it; open circles: gap and notification type without the score. The \emph{five score bins} curve is flat because it removes pushes only from its lowest-loss bin.}
\Description{The first plot shows that removing a push just after a send loses about half as many clicks as removing one after a long gap. At a ten percent cut in deliveries, the combined rule loses about 41 percent as many clicks as random removal, compared with 73 percent for five score bins alone.}
\label{fig:policy}
\end{figure}

Withholding the first push of a burst frees the most clicks for the pushes that follow, but when the filter scores that push it cannot know that more will follow; acting on it would require holding or merging pushes~\cite{okoshi2019deployment,fitz2019batching}, which our randomization does not test.
The filter does know how recently the previous candidate arrived, and a push that closely follows a sent push gets fewer clicks (Section~\ref{sec:results}).
When pushes are grouped by time since the last sent push, removing one that closely follows a sent push loses about half as many clicks as removing one after a long gap (Figure~\ref{fig:policy}a).
Our rules use the gap to the previous candidate instead, which stays fixed under A2.

\noindent\textbf{Rules.}
On user-days with at most 1,000 candidates, we group pushes by how recently the previous candidate arrived (six bins), the filter's score (five bins fixed on pilot data) and whether the previous candidate has the same notification type.
A rule removes cells in order of increasing estimated click loss per net delivery removed until it reaches the target cut, taking part of the last cell.
The \emph{five score bins} rule uses the score alone; the \emph{score + gap + type} rule uses all cells.
We rank cells on half the user-days and evaluate the rules on the other half.
Following Eq.~\eqref{eq:expansion}, a rule's click loss is the sum of single-removal effects plus the pairwise term for adjacent pushes removed together.
We omit pairs that are not adjacent and groups of three or more.
The gap-based rule removes more pushes from the same burst, so these omissions likely understate its loss more than the score-only rule's, especially at deeper cuts.

\noindent\textbf{Results.}
At a 10\% net delivery cut, the \emph{five score bins} rule loses 72.65\% as many clicks as random removal, gap and type alone lose 62.48\%, and \emph{score + gap + type} loses 40.55\% (Figure~\ref{fig:policy}b).
The combined rule loses \PcRelSaveTen{} fewer clicks than five bins alone and \BTwoPcRelSaveTen{} fewer on the five later days.
At a 30\% cut, the saving is \PcRelSaveThirty.

\noindent\textbf{Score resolution.}
At a 10\% cut, using single-removal effects, ten score bins lose 69.1\% as many clicks as random removal, down from 72.1\% for five. Splitting the five bins by type match also gives ten cells and lowers loss to 48.2\%.
We have not tested these rules against the filter's full score.

\noindent\textbf{Truncation.}
In simulation, with shared burst membership in place of type match, exact replay of all interactions, instead of adjacent pairs only, lowers savings over five bins from 26\% to 24\% at a 10\% cut and from 17\% to 12\% at a 30\% cut.

\noindent\textbf{Using this in a filter.}
As uplift models do~\cite{zhang2022instagram}, a filter should rank candidates by the clicks lost when they are withheld, which the randomized cohort provides as training labels, and the previous candidate's gap and notification type are computationally cheap features for that ranking.
The pairwise losses favor thinning bursts over deleting them, which our cell rules do not yet enforce.

\section{Related work and limitations}
\noindent\textbf{Volume and spacing.}
Online systems learn per-user frequencies or volume targets~\cite{zhao2018pinterest,gupta2016email,gao2018nearrealtime,yancey2020sleeping}, model how a notification changes the chance of a visit over time~\cite{yuan2019state}, set spacing thresholds empirically~\cite{ocejo2025dt}, use recency features~\cite{silberstein2023fori}, or penalize similarity to recent sends~\cite{sun2025instagram}; our results support the last, since substitution is stronger between pushes of the same notification type.
Field and log studies show that receptivity and fatigue depend on timing~\cite{iqbal2010notifications,pielot2014insitu,mehrotra2016myphone,fischer2010episodes,ma2016fatigue}.
In advertising, field experiments show that the spacing and frequency of exposures change their effect~\cite{sahni2015spacing,lewis2015wornout}, and a natural experiment shows that most click-throughs on recommendations would have happened without them~\cite{sharma2015causal}.

\noindent\textbf{Benefit of a send.}
Other systems learn the benefit of a send from logs~\cite{gauci2018horizon,obrien2022should,yuan2022offline,prabhakar2022moo}, or rank notifications by the activity each adds, using uplift models trained on randomly withheld notifications~\cite{zhang2022instagram} or on randomized send times and styles~\cite{xu2026bundle}.
These estimate what one push adds; we measure how nearby pushes' effects combine.

\noindent\textbf{Methods.}
Micro-randomized trials in mobile health randomize each decision and estimate excursion effects, with at most a few thousand participants~\cite{klasnja2015mrt,boruvka2018excursion,qian2021binary,bidargaddi2018prompt,bell2023notifications}; we use the same design on billions of decisions.
Carryover between treatments is the central difficulty in time-series experiments~\cite{bojinov2019timeseries}; we estimate the carryover itself, at gaps from seconds to hours.
Equation~\eqref{eq:expansion} applies low-order interaction expansions from work on interference~\cite{cortez2023lowerorder} and factorial designs~\cite{dasgupta2015factorial} to pushes removed over time, whereas off-policy estimators reweight logged actions~\cite{li2011unbiased,swaminathan2017slate}.

\noindent\textbf{Limitations.}
We measure push clicks only.
Clicks cannot separate people tired of pushes from people already in the app, and we do not measure people turning notifications off, which may track daily volume more than clicks do.
A withheld push still appears in the app, and some recovered clicks may reflect how taps on stacked pushes are credited.
The gap penalty mixes the filter's reaction with the recipient's, and effects are per user, with the policy and other users' activity held fixed.
Standard errors ignore that users recur across days, and the ranking and evaluation halves can share users.
We do not analyze scheduled pushes and test the rules only offline.

\section{Conclusion}\label{sec:conclusion}
Pushes in a burst substitute for each other.
A push followed within a minute adds only \AddLtOneM{} of the clicks credited to it, and the effect of a sent push on the next is gone within \FadeText, far sooner than a naive reading of logs implies.
A filter should thin same-type pushes that arrive within five minutes of each other, not space pushes hours apart.

\clearpage
\section*{Ethical Considerations}
We analyze existing randomized exploration logs from the notification system; no new intervention was run for this study.
Only push delivery is withheld; the in-app notification follows the normal ranking decision.

The analysis uses pseudonymous identifiers and was executed inside the company warehouse as aggregate-only queries; only cell-level sums were exported.
We do not infer individual preferences or claim a reduction in user burden.

\bibliographystyle{ACM-Reference-Format}
\balance
\bibliography{references}

\end{document}